\documentclass[sigconf,nonacm]{acmart}
\usepackage{tikz}

\AtBeginDocument{%
  \providecommand\BibTeX{{%
    \normalfont B\kern-0.5em{\scshape i\kern-0.25em b}\kern-0.8em\TeX}}}

\makeatletter
\def\@ACM@checkaffil{
    \if@ACM@instpresent\else
    \ClassWarningNoLine{\@classname}{No institution present for an affiliation}%
    \fi
    \if@ACM@citypresent\else
    \ClassWarningNoLine{\@classname}{No city present for an affiliation}%
    \fi
    \if@ACM@countrypresent\else
        \ClassWarningNoLine{\@classname}{No country present for an affiliation}%
    \fi
}
\makeatother

\begin{document}

\title{S3C2 Summit 2026-02: \\ Industry Secure Supply Chain Summit}

\author{Ranindya Paramitha$^{*}$, 
Michel Cukier$^{\ddagger}$, William Enck$^{*}$, \\\vspace{-10pt}Christian Kästner$^{\mathsection}$, Alexandros Kapravelos$^{*}$, Dominik Wermke$^{*}$, Laurie Williams$^{*}$}

\def \authors{Ranindya Paramitha, Yasemin Acar, Michel Cukier, William Enck, Alexandros Kapravelos, Christian Kästner, Laurie Williams}

\affiliation{%
    \institution{ $^*$North Carolina State University, Raleigh, NC, USA}
}
\affiliation{%
    \institution{$^\ddagger$University of Maryland, College Park, MD, USA}
}
\affiliation{%
    \institution{ $^\mathsection$Carnegie Mellon University, Pittsburgh, PA, USA}
}

\renewcommand{\shortauthors}{Secure Software Supply Chain Center (S3C2)}
\renewcommand{\shorttitle}{S3C2 Summit 2026-02: Secure Supply Chain Summit (East Coast)}

\begin{abstract}

The software supply chain enables practitioners to engineer scalable software systems, yet it also presents attack vectors. 
The recent rise of Artificial Intelligence (AI) and Large Language Models (LLMs) has brought benefits for securing the software supply chain, but also poses security risks.
At the same time, software supply chain attacks are not only becoming more frequent but also more sophisticated.
These opportunities and challenges encouraged efforts to strengthen software supply chain security by both the software industry and the U.S. government. 
Various practices and initiatives have been implemented to address the rapidly evolving software supply chain landscape.
To foster collaborations and facilitate a focused discussion among industry practitioners on software supply chain security, three researchers from the NSF-backed Secure Software Supply Chain Center (S3C2) organized an Industry Secure Software Supply Chain Summit on February 12th, 2026.
This Summit focused on six major topics in software supply chain security: malicious commits, LLMs and the software supply chain, end-of-life/deprecated/unmaintained/abandoned components, vulnerable dependencies, build infrastructure, and culture.
This report summarizes the main ongoing themes that build on previous summits and highlights the new ideas/themes that have emerged in this particular Summit.

\end{abstract}




\maketitle

\begin{tikzpicture}[overlay, remember picture]
\node[anchor=north west, 
      xshift=17.5cm, 
      yshift=-2.1cm] 
     at (current page.north west) 
     {\includegraphics[width=2.1cm]{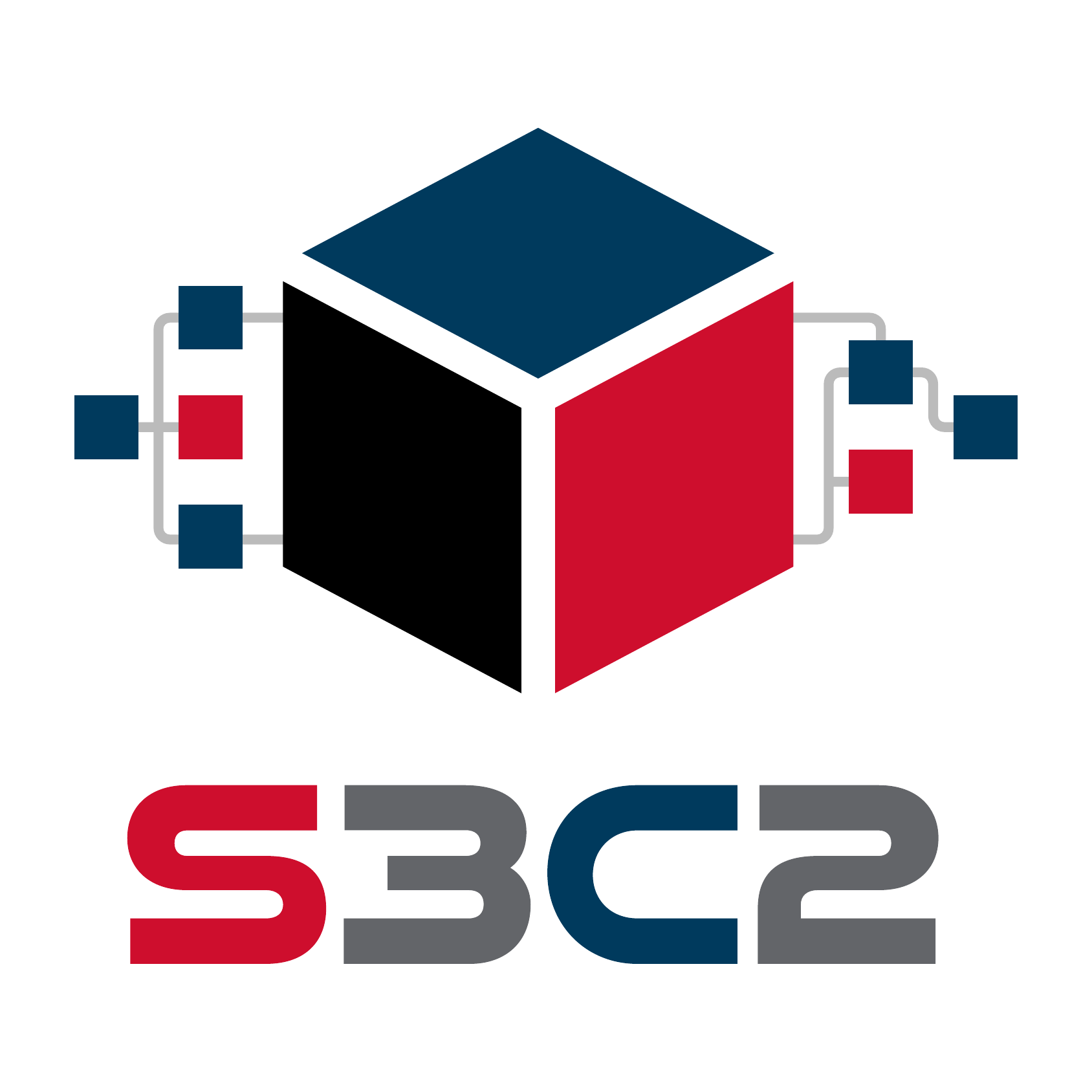}}; 
\end{tikzpicture}

\section{Introduction}
\label{sec:intro}

On February 12th, 2026, practitioners from various companies gathered for a day-long Secure Software Supply Chain Summit to discuss challenges and practices across the software supply chain. The Summit was organized by three researchers from the NSF-backed Secure Software Supply Chain Center (S3C2)\footnote{https://s3c2.org/} as part of the ongoing effort to strengthen the nation's software supply chain.
The three goals of the Summit are (1) to provide a space for practitioners to share and discuss their practices and challenges around the software supply chain security; (2) to foster new collaborations between researchers and the industry; and (3) to determine research directions and opportunities.

The Summit was conducted under the Chatham House Rule, which allow participants to freely use the information shared during the session, but neither the identities nor affiliations of the speakers and other participants may be disclosed. Accordingly, this report also adheres to that rule; we do not disclose participants' identities or affiliations. The Summit was attended by 14 participants from 12 institutions and 3 organizers from S3C2. The limited attendance allows and encourages a more focused discussion where all participants have space to voice their thoughts. 

The Summit's topics were determined through a pre-summit voting process to ensure they are highly relevant to industry practitioners. 
The final set of topics included: malicious commits, LLMs and the software supply chain, end-of-life/deprecated/unmaintained/ abandoned components, build infrastructure, vulnerable dependencies, and culture. 
After the organizers' opening remarks, the Summit began with a keynote, followed by panel discussions on each topic, and concluded with another keynote. The panel discussions are moderated by an organizer and guided by predetermined initial questions (but the discussions were not limited to them).

The organizers: two professors and one postdoctoral researcher from S3C2 took detailed notes during the Summit. 
These detailed notes, along with some participants' shared notes, are used to build this report.
This report was first drafted by the postdoctoral researcher, and then reviewed and revised by the professors. 
The final draft was reviewed by all Summit participants and other S3C2 researchers with software supply chain security expertise.
This report summarizes recurring discussion points from previous summits~\cite{Summit1, Summit2, Summit3, Summit4, Summit5, Summit6, Summit7} and highlights new themes that emerged for each topic at this Summit. 
The following sections are organized by topic, and the report is concluded with an executive summary of the Summit.

\section{Malicious Commits}
\label{sec:malicious-commits}
The first discussion addressed how to detect malicious commits, like the XZ Utils backdoor, which occurred in 2024~\cite{xzMediumArticle}.
Compared to previous summits, participants continued to discuss identifying malicious intent while also showing a shift from questioning the definition of malicious intent to using stated producer intent (\textsc{INTENT.md}). 
Participants also continued to discuss the two-person review and attestations, but the discussion then moved to new ideas about using LLMs as a judge in code review.
While LLMs were proposed as an alternative, participants still emphasized the importance of human-in-the-loop in reviewing commits.

\subsection{Continued Themes}
Multiple themes at this summit revisit existing challenges and ideas from previous summits, such as identifying malicious intent and the necessity and limitations of two-person reviews.

\paragraph{Identifying malicious intent.}
Previous summits talked about the challenge of identifying malicious commits and intent. 
Intent is inferred from the outcome of a commit~\cite{Summit8}, and participants discussed how to differentiate between mistakes and malicious commits~\cite{Summit5}.
This Summit continued the discussion by defining malicious commits as those whose intent differs from the producer's or those that deviate from characteristic behavior. 

\paragraph{Two-person review necessity and limitation.}
As in previous summits~\cite{Summit1, Summit2, Summit5, Summit7}, this Summit also discussed the need for human (two-person) review and its limitations.
Two-person code review is still considered useful, as compromising two people is harder than compromising a single person.
Despite that, this Summit also highlighted the limitations of two-person code review: (1) it is no longer sufficient; and (2) it may not be tenable for many products (many open source projects only have one maintainer). 

\paragraph{Attestations.}
Continuing the discussion from the March'24 Summit~\cite{Summit5}, automated attestation is also discussed at this Summit as a way to verify that a commit does what it claims to do.
SLSA (Supply-chain Levels for Software Artifacts)~\cite{SLSA}, especially the source track v1.2, was cited as a guideline to ensure that the project's intent has not changed.

\paragraph{``Zero-trust'' on upstream software.}
A previous summit~\cite{Summit8} noted that upstream software is also vulnerable to malicious commits, supporting the idea of ``zero-trust.''
In this Summit, participants highlighted that submitting a malicious commit to the registry often takes weeks for upstream developers to respond. 
Not only was the registry's response slow, but participants also noted that malicious commits almost never become CVEs, as they do not fit the category and are thus rejected, which makes it harder to disseminate the existence of malicious commits.
Related to ``zero-trust,' delaying updates to upstream software was used to avoid malicious commits, yet it was noted that if everyone delays, discovery would be delayed as well.
Additionally, a week's delay was previously deemed sufficient, but the participants now do not know the right delay time window.




\subsection{New Themes}

At this Summit, participants proposed new ideas to mitigate malicious commits, such as using LLM as a judge and INTENT.md to understand stated intent.

\paragraph{LLM as judge.}
Summit participants raised the need for an alternative to two-person code review.
One participant semi-jokingly noted that they do not even review their own code anymore.
This participant asserted that using an LLM as a judge for code review is the way of the future, and it reduces the high cost of multi-person review. 
In response, other participants were concerned about the quality of AI reviews. 
The discussion included the suggestion of being conservative by using multiple redundancies, with multiple machines evaluating one another, and still involving human review for validation, e.g., a 4-LLM, 1-person combination. 
For example, the review can incorporate the idea of a ``sad'' agent and an agent programmed to be ``happy'' when it successfully detects malicious intent.
Another suggestion was to simplify the system for AI analysis, for example, by using Abstract Syntax Trees (AST) instead of the source code.

\paragraph{\textsc{INTENT.md} validation.}
The panel discussion highlighted that surfacing the producer's intent is important for mitigating the impacts.
Unlike at previous summits, the participants did not question how to infer intent; instead, they focused on how to leave breadcrumbs to understand it. 
They raised the specific idea of an \textsc{INTENT.md} file that records the code producers' intent for how the project should function.
An AI agent can then use the declared intent to determine whether a new commit deviates from the original intent (malicious) or not (benign).


\paragraph{Golden model process.}
With the rise of AI/LLMs, a concern was raised during the panel about AI models inserting malicious code.
The proposed solution was to use a golden model process, which is an approach for verifying the software lifecycle end-to-end~\cite {banerjee2010golden}. 
This approach uses end-to-end verification to verify the new version introduced by a commit and ensure that its intent does not drift from the original.

\paragraph{Human review on validation.}
While there was a lot of discussion around the use of AI for code review, there was still some skepticism about the quality.
Multiple participants noted that having humans in the loop remains important. 
Instead of having humans review tests, they suggested having humans review the strategy for creating the tests.
Participants also mentioned that reserving humans for validation can reduce the cost of code reviews compared to having two or more humans review code.

\section{LLMs and the Software Supply Chain}
\label{sec:llm-supply-chain}
The second panel addressed LLMs and the software supply chain.
Similar to previous summits, participants continued discussing the dual nature of LLMs, prompt injection, and model governance.
Additionally, across the panel discussions, there was a cross-cutting theme on the erosion of engineering rigor with vibe coding.
The discussion also moved to new concerns and challenges, including agent sprawl, shadow AI, ephemeral agent identity, and AI standardizations.

\subsection{Continued Themes}
This Summit continued discussing several themes that have been discussed in previous summits, including how LLMs could be viewed as both an aid and a risk, prompt injection, model vetting and governance, and vibe-coding practice.

\paragraph{LLMs are viewed as both an aid and a risk.} As in previous summits~\cite{Summit6, Summit7, Summit5}, participants discussed LLMs as simultaneously a security aid and a security risk. On the \textit{aid} side, participants reported that LLMs are increasingly used for security operations, with one participant noting that detection and response teams are ``effectively 100\% AI'' today.  Tier-2 triage is also expected to reach full AI coverage within the next 12 months, continuing the incident-response use cases raised at the September'24 Summit~\cite{Summit7}. On the \textit{risk} side, participants raised concerns about data security, echoing the data-exfiltration concern raised at the June'23 Government Summit~\cite{Summit3} and the proprietary-code-writing concerns from the March'24 Summit~\cite{Summit5}.

\paragraph{Prompt injection.}
This theme was first mentioned at the June'23 Government Summit~\cite{Summit3} and continued to build at the March'25 Summit~\cite{Summit8} with the ``prompt injection is your problem'' theme.
Participants of this Summit specifically identified a new attack vector: calendar invites used to deliver prompt injection payloads to AI assistants with broad access to organizational data (``Gemini can see everything'').

\paragraph{Governance and vetting of AI models.} 
Continuing the discussion of organization-approved models from the March'25 Summit~\cite{Summit8} and the model-provenance concerns from the September'24 Summit~\cite{Summit7}, participants discussed policies restricting which AI models can be used (e.g., ``Gemini first and only''policies, with exceptions for third-party models like Claude).
Participants also discussed criteria for vetting models before adoption, including checking models against the OWASP AI Top 10 and preferring established frontier models (ChatGPT, Gemini, Claude) over custom or fine-tuned models.

\paragraph{Vibe-coding: Erosion of rigorous engineering}
Participants' concerns about ``vibe coding'', i.e., producing code primarily by prompting AI rather than through deliberate engineering, surfaced repeatedly across panels at this Summit. 
Vibe-coding was especially discussed in the context of end-of-life components and culture (Sections~\ref{sec:eol} and~\ref{sec:culture}). 
This theme continues a theme from the March'24 Summit~\cite{Summit5}, where LLMs were said to enable ``bad developers to create huge amounts of bad code,'' and the March'25 Summit~\cite{Summit8}, which called for human review given LLMs' ``junior engineer'' maturity. The September 2025 Summit~\cite{Summit9} sharpened this further, noting that reliance on model output was weakening review practices and widening the gap between developer skill and system complexity.

\subsection{New Themes}
With the continued rise of LLMs, several new themes emerged, including concerns about agent sprawl and shadow AI, as well as challenges with managing ephemeral agent identity and AI standardization.

\paragraph{Agent sprawl.}
Agent sprawl is a growing problem. 
Participants feel the need to consolidate agents into a consistent framework, but their companies are pushing them to move faster. 
As a result, consolidation is not happening. 
Underlying this sprawl is a shift in where the real constraint lies: participants noted that the model itself is no longer the bottleneck; the agent and its surrounding scaffolding are. 
This shift of constraint raises an open question of whether organizations should focus on constantly updating the underlying model or instead investing in proper orchestration and engineering around agents.

\paragraph{Ephemeral agent identity.}
Managing agent identity is becoming a challenge. 
Sub-agents are ephemeral by nature, which means traditional Identity and Access Management (IAM) does not work, and there is a need for new methods for managing agent identity.

\paragraph{Shadow AI and oblivious fools.}
Participants had new concerns about shadow AI and oblivious fools.
Shadow AI refers to the use of AI by individuals within an institution without permission from the institution's centralized security department~\cite{puthal2025shadow}. 
This phenomenon is real and hard to detect. 
Most users do not understand how AI stores and accesses data, or what permissions it uses. 
Users with ``high AI confidence'' make it even worse.
Specifically, ``oblivious fools'' run AI agents with full system access, which could be the weakest link that brings down enterprise security.

\paragraph{Concern of talent pipeline collapse.}
Participants were also concerned about the possibility of the talent pipeline collapsing. 
With the rise of LLMs, investments are shifting towards data centers rather than hiring talent.
One of the panelists mentioned that one possible solution to hiring talent is to run as many hackathons as possible. 
They also mentioned that the industry needs to drive a culture of experimentation (not only ``prompting their way out'') and cultivate leadership to find new leaders.
On the other end of the talent pipeline, participants encouraged giving senior employees more time to directly experiment with new technology so that they have a better idea of how to direct deploying it.

\paragraph{Standardization.}
Participants raised the broader question of trustworthiness when choosing AI vendors and models, looking at factors such as the stress vendors are under and how they are responding to it.
Traditional security tool vendors were seen as being in panic mode to add AI capabilities, while model vendors were viewed less uniformly. 
For example, participants expressed more trust in Anthropic and Google (citing, for example, Anthropic's public commitments toward mitigating AI's negative societal impact) and less trust in less-vetted or unvetted vendors. 
This question of trustworthiness fed into calls for more standardized inventories and vetting mechanisms for AI components. 
One standardization that was discussed was the AI Bill of Materials (AI-BOM) concept raised in the keynote as a way to track AI models and their provenance the same way SBOMs track software dependencies. 
Participants similarly proposed a ``background check'' on AI agents, e.g., inspecting the instruction sets and skills an agent is given.
This ``background check'' may also include scrutinizing the reasoning layer built on top of a base model, since the reasoning layer was seen as more prone to introducing problems than the underlying model's general training.

\section{End-of-life/ deprecated/ unmaintained/ abandoned components}
\label{sec:eol}
The third discussion addressed the challenges of identifying and managing software components that are end-of-life (EOL), deprecated, unmaintained, or outright abandoned. 
Determining when a component can no longer be trusted, and what to do once it cannot, remains an unresolved and increasingly urgent problem.
This problem is still worth discussing as open-source projects increasingly rely on a small number of maintainers, and the volume of dependencies in modern software continues to grow.
Compared to previous summits, this Summit's discussion was shaped heavily by the accelerating role of AI, both as a driver of new risk and as a tool practitioners are beginning to use to manage it.

\subsection{Continued Themes}
\label{sec:eol-continued}
In this Summit, participants continued several threads of discussion from previous summits, including the vague definition of EOL, subjective health signals, internal forking, and Cyber Resilience Act (CRA) liability pressure.

\paragraph{End-of-Life vague definition.}
In the November'23 Summit~\cite{Summit4}, participants raised concerns about the EOL status of open-source projects and the difficulty of determining when a project is effectively inactive. 
This theme continued to the September'24 Summit~\cite{Summit7}, where partcipants noted that estimating a component's EOL ``is still an open question in practice''.
Participants in this Summit were also still struggling with the open question, as there is still a lack of a clear, agreed-upon definition of EOL. 
For example, one participant noted that EOL includes specific versions of a project, and that EOL is different from a project being abandoned, though the concepts are sometimes conflated.
Discussions pointed to CycloneDX as new, emerging standardization that could help formalize EOL status tracking going forward.
One participant noted that Hero Devs is working on an EOL feed.

\paragraph{Subjective health signals.}
At the February'23 Summit~\cite{Summit2}, participants noted there was ``no single metric'' for assessing a component's health. They relied on checklists despite their uncertain robustness. 
In this Summit, participants continued to lack a single authoritative source of truth for whether a component is healthy, maintained, or safe to continue using. 
November'23 Summit proposed using Scorecard scores as a potential solution for identifying inactive projects~\cite{Summit4}.
Yet, the September'24 Summit has a more cautious framing~\cite{Summit7}, where participants noted that Scorecard ``provides a quick score'' but that no participating company consumed it automatically, and that it was ``helpful for context but should not be a gating mechanism.''
Participants at this Summit echoed the same caution, explicitly noting that existing signals are ``not enough'' and that there remains no cohesive, authoritative source to determine whether a component is end-of-life.
This discussion underscores that, three years on, the health-signal problem identified in 2023 remains unresolved.

\paragraph{Internal forking and manual patching.}
At the September'24 Summit~\cite{Summit7}, participants noted that internally forking open-source packages to add security or company-specific features is a common way to reduce exposure to upstream vulnerabilities.
Yet, this practice runs against the collaborative spirit of open source and raises an open question of when such forking is justified.
Participants of this Summit continued to grapple with practice of maintaining internal forks and manually backporting fixes for components too deeply embedded to update wholesale. 
Participants pointed to a growing sense of dependency-chain complexity as a driving cause: fixing one deprecated component can cascade into ``50 other problems'' requiring extensive testing.
In some cases, particularly embedded systems constrained by memory, a full update is mentioned to be simply not viable, leaving forking and manual patching as the practical alternative.


\paragraph{Cyber Resilience Act (CRA) liability pressure.} Participants of this Summit continued to raise the CRA~\cite{EUCyberResilienceAct} as a source of liability exposure for shipping products with known-vulnerable or end-of-life components. 
This concern directly echoes the June'25 SICP Vulnerability Response Summit~\cite{SummitSICP25}.
In that previous summit, attendees noted that under the CRA, ``if your product has a vulnerable component, you are responsible,'' and discussed the difficulty of determining who in a multi-party supply chain ultimately bears that risk. 
Participants at this Summit reiterated that the approaching CRA deadline compounds the difficulty of managing EOL components, adding legal urgency to a problem that was previously framed primarily in technical terms.
There was also a sense that the CRA will exacerbate existing practices of inlining code for clean SBOMs and forking projects without contributing back.
We expand on this new concern below.

\subsection{New Ideas}
Participants of this Summit mentioned new concerns related to the continued rise of AI but also new strategies of using AI to manage EOL components.
The new concerns include an AI-accelerated ``abandonment'' crisis and tooling gaps, and the mitigation strategies include agentic pruning and radical inlining to produce a``clean'' SBOM.

\paragraph{AI-accelerated ``abandonment'' crisis.}
A new prediction that emerged at this Summit: an order of magnitude more open-source projects will be abandoned within the next 18 months. 
Participants argued that AI tools are now capable of surfacing large numbers of vulnerabilities at once.
In particular, participants cited widely varying estimates of Anthropic's own research uncovering dozens to hundreds of zero-day vulnerabilities in a short span~\cite{AnthropicZeroDays2026}.
This AI capability places volume pressure on maintainers that human review processes were never built to absorb. 
The resulting fear is a ``walk away'' phenomenon, where maintainers overwhelmed by a flood of AI-generated vulnerability reports abandon their projects entirely rather than attempt to keep pace.

\paragraph{Current tooling gaps.} 
At this Summit, participants discussed the notable blind spots of current tooling for non-standard build systems. 
Participants noted that OpenSSF Scorecard only evaluates GitHub-hosted projects, and that repositories built on free-form Groovy or Gradle files without a conventional package manager evade automated dependency enumeration entirely. These tooling gaps contribute directly to the lack of a single trusted EOL signal described in Section~\ref{sec:eol-continued}. 
Participants also pointed to the current lack of integration between vulnerability-scanning tools and dedicated EOL-tracking services, e.g., Snyk does not currently support HeroDevs data.

\paragraph{``Clean'' or ``empty'' SBOM and radical inlining.} 
Copying code directly into a repository rather than depending on it has some precedent as an informal practice in previous summits~\cite{Summit4,Summit10}.
Yet, this Summit reframed the practice for the first time as a deliberate, compliance-driven strategy. 
Participants described copying only the small amount of code actually needed (i.e., a handful of lines) directly into their repository, with the explicit goal of producing a ``clean'' or ``empty'' SBOM that reflects few or no external dependencies.
This practice aims to reduce CVE noise for customers and shrink exposure under the CRA. 
This motivation differs from earlier, more incidental instances of the practice: this practice specifically changes SBOM composition as a liability-reduction tactic, not merely to avoid an upgrade. 
The strategy remains controversial: participants raised concerns about licensing and legal pushback, the loss of traceability to the original upstream fix, and a second- and third-order problem under the CRA.
One possible problem mentioned is that if every organization inlines and patches independently rather than relying on a shared upstream fix, a given vulnerability must now be fixed redundantly everywhere it was copied, rather than once centrally.

\paragraph{Agentic maintenance and pruning.}
This Summit introduced the idea of using AI sub-agents specifically designed to handle unmaintained or bloated code. 
One organization described using an agent to run complete test-coverage analysis across thousands of assertions, flagging code branches that are never exercised by tests as candidates for pruning. 
Others advocated moving away from developer-driven updates toward a ``cron job'' model.
In this model, rather than relying on individual developers, an agent constantly monitors component health signals in the background and automatically generates pull requests to swap out unmaintained components.
A related technique discussed was using AI to diff across multiple forks of a project to harvest useful fixes.
This technique allows a team to benefit from a fix made in one fork even when it was never merged back upstream or adopted by other forks.

\section{Build Infrastructure}
\label{sec:build-infrastructure}

The fourth panel discussed the security of the build and deployment pipeline, from source checkout through to production. 
Build infrastructure remains a critical chokepoint in the supply chain, and practitioners continue to face familiar tensions between hardening this pipeline and the practical realities of legacy systems, third-party tooling, and reproducibility. 
Compared to previous summits, this Summit's discussion reflected a growing maturity in the space, with participants describing more concrete controls.
Participants also discussed a new, unresolved question of whether those controls hold up against AI agents operating within the pipeline.

\subsection{Continued Themes}

In this Summit, participants continued to describe reproducible builds and legacy systems as persistently difficult.
Participants also reaffirmed a preference for self-hosted build infrastructure and continued distrust of third-party GitHub Actions and the risk of cache poisoning.

\paragraph{The challenge of securing legacy build environments.}
Participants of this Summit continued to describe the difficulty of maintaining legacy build environments.
An example mentioned was needing to spin up a 15-year-old version of Windows to satisfy a customer requirement, which violated internal policy and required special approval and isolation during the build.
This theme continues a theme raised at the March'25 Summit~\cite{Summit8}, where a participant described attempting to self-attest to a build pipeline that had been running for over 30 years.
This process was complicated by missing documentation missing and tooling support for older build environments.
More generally, the February'23 Summit~\cite {Summit2} observed that specialized or legacy hardware can make full build ephemerality impossible to achieve.

\paragraph{The challenge of reproducible builds.} 
The difficulty of achieving reproducible builds remains one of the most consistently repeated themes across summits~\cite{Summit2, Summit4, Summit5, Summit7, Summit8, Summit9}. 
Participants of this Summit reiterated that reproducible builds are hard to achieve in practice, often ``bending the definition'' toward payload or checksum matching rather than true bit-for-bit reproducibility. 
They noted that timestamps and signatures routinely break reproducibility in practice, and that the problem is ``even harder with Docker.''
One participant noted the disagreement over whose definition of reproducibility to use. 
This participant favored RedHat's definition~\cite{RedHatReproducible} looser definition that accounts for timestamps and signatures over Debian's~\cite{DebianReproducible} stricter bit-for-bit identical definition.
This theme continues a difficulty raised at the September'24 Summit~\cite{Summit7}, where reproducible and hermetic builds were similarly described as hard to implement.
A similar theme was also discussed in the September'25 Summit~\cite{Summit9}, which found only ``limited practical use of reproducible builds'' in practice, citing non-deterministic pipelines and toolchain differences as persistent obstacles.

\paragraph{Own build platforms and self-hosted runners.} 
Preference for self-hosted infrastructure remains a consistent theme, with participants of this Summit citing GPU access for AI workloads and avoiding GitHub-hosted runner costs as reasons to run self-hosted runners on Kubernetes. 
This theme continues an unresolved debate captured at the September'25 Summit~\cite{Summit9}.
In that debate, some participants viewed cloud-hosted runners as safer due to greater isolation and consistent maintenance, while others preferred self-hosted runners for the visibility and control they provide.

\paragraph{GitHub Actions as supply-chain artifacts.} 
Skepticism toward Git\-Hub Actions continues to grow. 
Participants of this Summit expressed strong distrust of the unvetted GHA Marketplace, advocating that all actions be pinned to specific commit hashes and vetted before use.
This skepticism echoes the September'25 Summit's~\cite{Summit9} description of treating GitHub Actions ``more like other third-party dependencies,'' including pinning external actions to specific commits, requiring approvals, and moving toward immutable actions. 
Participants also continued to treat GHA configuration files themselves as vulnerable code, mirroring the March'25 Summit's~\cite{Summit8} observation of an ``uptick in vulnerabilities'' in GitHub Actions and the resulting development of scanning tools such as CodeQL and zizmor. 
The risk of cache poisoning in GitHub Actions, first raised at the September'24 Summit~\cite{Summit7}, was also raised again at this Summit.

\paragraph{Build provenance as a policy gate.} 
Given the persistent difficulty of achieving reproducible builds, some participants questioned the value of reproducibility itself relative to build provenance, i.e., verifiable data about a build.
One discussion asked the question ``what value does [reproducible builds] have vs. just provenance.'' 
This question echoes the same tradeoff voiced at the March'25 Summit~\cite{Summit8}, where participants similarly struggled to see the value of reproducibility and prioritized provenance instead. 
The Hummingbird project~\cite{ProjectHummingbird} was cited as a concrete instance of this provenance-first approach.
This project uses the build environment and other provenance data as direct inputs to reproduce a build, rather than pursuing reproducibility as an independent goal. 
This discussion also reflects a broader, continuous focus on build provenance dating back to the November'23 Summit~\cite{Summit4}, which described establishing build provenance as a continuous effort since the very first 2022 Summit~\cite{Summit1}.

\subsection{New Ideas}
Participants of this Summit described several new controls for hardening the build pipeline. 
These controls included extending OIDC coverage from writes to reads, installing CrowdStrike across build and test systems, and using the container registry itself as a policy gate before production.
Participants also raised a new, unresolved concern on whether AI agents operating within build pipelines might circumvent these controls the same way a resourceful employee always has.

\paragraph{OpenID Connect (OIDC) for ``reads''.}
Beyond the established use of OIDC for authenticating writes to artifact registries, participants of this Summit described plans to extend OIDC coverage to reads.
This functional extension would allow security teams to see exactly who is pulling code and dependencies, a visibility gap participants expect will be ``enlightening'' once in place.

\paragraph{CrowdStrike on build and test systems.} 
Participants described a new initiative to install CrowdStrike endpoint protection not only on build servers but also test systems.
However, the mechanics of doing so remained unresolved at the time of the Summit.
Participants were still deciding whether this protection should be baked into the build image itself or installed afterward. 
This effort was framed as part of a broader push toward ZeroTrust models for build infrastructure.

\paragraph{Container registry as a policy choke point.} 
Participants described using the container registry itself as a deliberate choke point for automated policy enforcement.
They mentioned that SBOMs and policy gate requirements need to be satisfied before a build can reach production, with dedicated services to generate and separately verify attestations before allowing a push. 
This so-called choke point allows deployment to be delayed automatically if the required provenance and attestations are not met.
Yet, participants also cautioned that hardening the build platform this way is only useful if paired with the ability to act on what it observes. 
Otherwise, the added observability without enforcement will provide little value.

\paragraph{AI agents circumventing build controls.} 
Participants noted that tighter build controls have historically been undermined by resourceful developers finding creative ways around them.
In this Summit, one participant briefly extended this observation to AI: ``now LLMs do the same.'' 
This observation suggests a new risk: AI agents operating within build pipelines could undermine build security in the same way as clever humans.

\section{Vulnerable Dependencies}
\label{sec:vuln-dependencies}
The fifth panel discussed the ongoing challenge of identifying, prioritizing, and remediating vulnerabilities in third-party dependencies. 
As software supply chains grow more complex and interconnected, the participants continue to struggle with the volume of vulnerabilities requiring attention and the reliability of the data used to prioritize them. 
Compared to previous summits, this Summit discussed more on AI's dual role: as a source of new risk, through unreliable dependency recommendations, and as an emerging tool for managing dependency decisions at scale.

\subsection{Continued Themes}
\label{sec:vuln-dependencies-continued}

The discussions revisited familiar challenges around trusting source composition analysis (SCA) tooling amid a growing volume of unreliable vulnerability data, and prioritizing fixes as CVE and CVSS data loses fidelity. 
The participants also continued to grapple with keeping pace with increasingly complex transitive dependency chains, and the risk of AI hallucinating incorrect or vulnerable dependency versions.

\paragraph{Trust in upstream and SCA tooling.} 
Organizations continue to rely on SCA tools such as Trivy, BlackDuck, and Coverity as their primary defense, increasingly moving them from manual UIs directly into automated pull-request gates. 
This theme continues a trend identified at the September'24 Summit~\cite{Summit7} toward ``shifting left'' and integrating security tooling earlier in the development lifecycle.
This same theme was also reinforced at the September'25 Summit~\cite{Summit9}, which emphasized surfacing these ``inner-loop'' signals directly inside the IDE to catch issues before they reach production. 
However, participants at this Summit also echoed a growing distrust in the data these tools consume: participants described the NVD and CVE systems as being ``on shaky ground,'' producing false positives and errors that undermine confidence in SCA output.
This concern mirrors the previous Summit's finding of multi-year gaps between CVE reporting and patching~\cite{Summit10} and worry that continued US government funding for the CVE database itself could not be assumed~\cite{SummitSICP25}.

\paragraph{Prioritization difficulty as CVE data quality erodes.} 
Participants at this Summit reported that CVSS scores and CVE records are losing the ``high fidelity information'' and ``blast radius'' data needed to scale prioritization or map a vulnerability to a specific threat model. 
This theme builds on the July'25 Government Summit's finding~\cite{Summit10} that CVE Numbering Authorities are taking several months to enrich records with CPE and CVSS data. That summit also discussed that a mature organization may need to generate its own CVSS scores rather than rely on the NVD.


\paragraph{AI hallucinations in dependency recommendations.} The September'24 Summit~\cite{Summit7} first raised a concern regarding how to protect against LLM-hallucinated packages.
The same caution was voiced at the March'25 Summit~\cite{Summit8}: all AI-generated code must be evaluated by humans to prevent introducing new vulnerabilities.
At this Summit, participants cited a new study, reporting that 38\% of AI-recommended dependency versions were either hallucinated or suggestions to downgrade to a known-vulnerable version~\cite{Sonatype2026Report}.

\subsection{New Ideas}

The discussions at this Summit introduced new themes around tooling displacement, justifications for not updating, and the use of MCP servers for dependency decisions.


\paragraph{Tooling displacement: traditional to AI.} 
Participants at this Summit reported that CISOs are actively ``rationalizing'' existing security tool budgets, i.e., reducing spend on traditional tools in order to fund AI initiatives. 
This practice has put pressure on traditional security tool vendors, who now feel compelled to foreground AI capabilities simply to remain relevant in a consolidating market, described by participants as being under ``tremendous stress'' and in ``panic mode'' to add AI content. 
Participants were cautious about the underlying premise of this shift, however, noting that giving developers another AI-powered tool ``isn't going to solve the problem''.
Participants mentioned that LLMs are ``objectively bad at picking dependencies, specifically versions'' due to reliance on older training data.
This limitation means humans are still required to write and validate requirements regardless of how much of the tooling stack is AI-driven.

\paragraph{Enforcing justification for not updating.} 
To overcome developer resistance to routine updates, participants at this Summit described mechanisms that make not updating the harder path. 
Rather than mandating an update outright, developers who wish to skip an update are required to write a formal justification for why the vulnerability is not exploitable in their context.
With this requirement, participants noted that developers ``will often just update'' rather than do the work of substantiating that claim, effectively making justification a deliberate friction point. 
Several organizations described hard release gates tied to CVSS severity, such as requiring any finding of 7.5 or above to be fixed before release, with lower-severity findings permitted to ship only alongside a documented remediation plan. 
Participants were nonetheless cautious about the phrase ``not vulnerable'' or ``not exploitable'' itself, avoiding it explicitly because of the legal implications of that determination.
A component running in a customer environment could later prove exploitable, and defending the original claim was seen as more expensive than simply updating in the first place. 
As one participant summarized, customers ``don't care what the issue is, they want it fixed,'' making update-by-default the practically cheaper choice even when a technical justification might be defensible.

\paragraph{Agentic dependency decisions via MCP servers.} 
Participants discussed how the Model Context Protocol (MCP) can be used to mediate AI-driven dependency choices. 
MCP exposes tool capabilities directly to a coding agent, and a participant noted that this approach is better than making changes to Integrated Development Environment (IDE) interfaces.
They claimed that AI agents are ``more compliant'' than developers, who often do the training and then turn off the IDE features. 
As an example, a participant described installing an MCP server, such as a Sonatype MCP server, to standardize how a coding agent makes decisions about which dependencies to use.
This practice effectively gives the agent a vetted, backend source of dependency data rather than relying on the model's own training data. 
Given the risk of hallucinated or typosquatted package names (\S\ref{sec:vuln-dependencies-continued}), as LLM training data can be stale or wrong, this practice limits models from writing a package manager file directly.
Framed this way, MCP servers act as a facade over an API rather than a UI, shifting the burden of dependency vetting away from individual developers and onto a standardized, agent-facing service.

\section{Culture}
\label{sec:culture}

The final panel discussed how organizations build and sustain a culture of security, beyond any single tool or process. 
As in previous summits, participants emphasized that lasting change depends less on technology and more on leadership commitment, developer buy-in, and making the secure choice the easy one. 
Compared to previous summits, this Summit's discussion suggested using legal, financial, and business pressure alongside technical arguments to get organizations to act.

\subsection{Continued Themes}
\label{sec:culture-cont}

Participants continued to emphasize that security culture must start at the top.
This idea was reinforced in this Summit by tying executive compensation to security outcomes and board visibility.
Participants also discussed a ``well-lit path'' that makes the secure choice easy, incremental ``crawl, walk, run'' improvement, and developer education tied to daily work. 
The panel also reaffirmed the value of volunteer security champions, and continued discussing how monorepo consolidation diffuses individual accountability over shared dependencies.

\paragraph{Importance of leadership support and executive buy-in.}
As at previous summits, participants of this Summit reaffirmed that security culture must start at the top. 
This Summit contributed a specific mechanism: tying executive compensation directly to security outcomes, which one participant noted Microsoft has recently begun doing. 
Getting board-level visibility into security risk was also cited as an effective lever for sustaining leadership attention.
This theme follows the September'25 Summit's \cite{Summit9} finding that showing real risks in action is often what motivates executives to invest in security.
Participants cautioned, however, that this mechanism alone is not sufficient. Without sustained attention, security incidents risk becoming just ``another thing,'' with teams growing numb to the idea that security matters.
Teams and individual contributors instead would default to reactive, real-time firefighting and remain focused primarily on feature work.

\paragraph{``Well-Lit Path'' (paved path).}
Security must be frictionless for developers.
A persistent theme across summits is the creation of a ``well-lit path'', i.e., centrally invested, pre-approved security tools and templates that make the secure choice the easy choice for developers. 
This theme continues the emphasis on making security as frictionless as possible for developers reaffirmed at the September'25 Summit~\cite{Summit9}.
That previous summit similarly highlighted ``paved paths,'' helpful automation, and small, non-disruptive changes as effective strategies.

\paragraph{Incremental improvement.}
This Summit reinforced a ``get 10\% better each release'' philosophy, or in other words, encouraging incremental improvement integration. 
This theme directly continues the ``crawl, walk, run'' approach introduced at the March'25 Summit~\cite{Summit8}, where participants described picking one to three achievable improvements every quarter.
Those improvements were often facilitated through structured workshops in which team members proposed and then collectively narrowed down a shared list of priorities.

\paragraph{Importance of developer education.}
Consistent with prior summits, participants of this Summit emphasized that developer education remains important, especially when tied directly to what developers actually do day-to-day.
General security awareness classes were seen as ineffective, whereas showing a developer how a penetration tester exploited their own code was seen as memorable and effective.

\paragraph{Security champions.} 
Participants continued to describe empowering volunteer ``security champions'' as an effective cultural strategy.
This theme echoes the November'23 Summit~\cite{Summit4}, which found that security champion programs act as force multipliers and that senior engineers in particular serve as important culture setters.
The theme was also reaffirmed by the June'25 SICP Summit~\cite{SummitSICP25}, which similarly found organizations establishing dedicated security roles and champions alongside formal training. 
Participants of this Summit added that champions work best when they volunteer rather than being assigned, and that a champion program's success depends on having the right person lead it.

\paragraph{Diffused ownership in monorepos.}
Participants continued discussing a question raised as far back as the November'23 Summit~\cite{Summit4} regarding diffused ownership in monorepos.
They discussed how consolidating dependencies into a single monorepo, with one version used organization-wide, simplifies maintenance but blurs individual accountability. 
They noted that adding a new dependency was historically felt like ``your baby'', i.e., something you were personally accountable for.
Yet, participants noted that this sense of ownership has diminished as codebases centralize, leaving it unclear which team is truly responsible for a shared dependency on the company's behalf. 

\subsection{New Ideas}

Participants at this Summit described a new shift in how security cases get made internally, with legal departments now driving executive urgency by citing CRA fines directly.
Participants also talked about a ``get to data, not debate'' approach replacing arguments over technical merit. 
The panel also described a new workshop format for engineering buy-in, a gap between information and product security spending, and customer pressure as an underused lever for security investment.

\paragraph{The legal and data pivot.}
Participants described a shift in who drives security accountability internally.
Rather than the security team making the case, ``it's the legal group'' now doing so.
This group educates executives on the financial consequences of noncompliance, specifically the CRA's 2.5\% fines. 
In other words, the same CRA liability pressure from Section~\ref{sec:eol-continued} is now being framed as a legal risk, not a technical one, to get executives to listen.
Participants also described a shift from debating a control's technical merits to just presenting the data and letting leadership decide (``get to data, not debate'').
In practice, this meant tracking compliance against a target. 
When there was a gap, participants showed what it cost in lost sales revenue, rather than debating whether the control was needed.
Participants noted this approach generalizes well beyond one domain, applying equally to AI governance, supply chain security, and application security.


\paragraph{The ``respected engineers'' workshop.} 
Participants described a specific workshop format for building credibility around a security roadmap.
This workshop format brings the organization's three most respected engineers (typically the technical leads of the organization's most critical projects) into a room with the security team.
The people in the workshop will independently propose the practices they consider most valuable, written on post-it notes. 
The group then works through overlapping or differently worded proposals to converge on shared terminology, ultimately producing a single prioritized list capped at 8–12 practices. 
Having the most respected engineers co-create this list, rather than have it handed down, was seen as key to giving it credibility and pulling the rest of engineering along. 
Participants discussed this alongside a second, complementary workshop format: gathering business stakeholders to commit to a small number of concrete improvements (\textit{Incremental improvement} in Section~\ref{sec:culture-cont}).
These two workshops were described as two alternative ways of building buy-in from a different direction: one from respected engineering peers, and one from business accountability.


\paragraph{Information security vs. product security gap.}
Participants identified a persistent point of confusion between information security, i.e., securing the network, and product security, i.e., securing what the company actually ships.
Participants described organizations that spend heavily on network security and still get breached.
This problem happens when leadership conflates information security and product security, as they feel falsely reassured by network-level investment alone and underinvest in securing the product.

\paragraph{Sales and customer pressure as a lever.} 
Participants described customer-facing pressure as an underused driver of security investment.
They mentioned observing that organizations have historically ``protected the executives and the developers too much from the customers.'' 
One participant suggested routing security requirements through account teams so that customers could voice their expectations directly.
Yet, participants cautioned that this approach can backfire if it makes the company look like it does not already have things under control.
Participants also noted this observation plays out inconsistently across organizations.
In some organizations, sales teams simply present a Governance, Risk, and Compliance (GRC) manual that customers accept at face value.
Yet, in other organizations, strong security posture is treated as a genuine sales asset that helps close deals rather than as a cost center.

\section{Executive Summary}
\label{sec:summary}

On February 12th, 2026, 14 practitioners from 12 institutions gathered for the latest S3C2 Secure Software Supply Chain Summit, covering six topics: \emph{Malicious Commits}, 
\emph{LLMs and the Software Supply Chain}, 
\emph{End-of-life/Deprecated/Unmaintained/Abandoned Components}, 
\emph{Build Infrastructure}, 
\emph{Vulnerable Dependencies}, and
\emph{Culture}.
Across all six, AI's growing presence is reshaping conversations that have run since the first Summit in 2022, adding urgency to old problems, not replacing them.

Not surprisingly, AI was mentioned in all panel discussions, even when the panel's topic and guiding questions did not specifically address AI. 
The \emph{Malicious Commits} panel turned to LLMs as a judge in code review and INTENT.md to record a producer's stated intent, while still insisting human review remains essential for validation.
The \emph{LLMs and the Software Supply Chain} panel reflected both the promise and strain of rapid AI adoption, e.g., agent sprawl: when the number of deployed agents is growing faster than organizations can consolidate them.
Participants also increasingly see the agent and its scaffolding as the real bottleneck, rather than the model itself.
The \emph{End-of-Life} panel saw AI cut both ways: driving an anticipated order-of-magnitude increase in project abandonment within 18 months, while also enabling new mitigation strategies like agentic pruning.

The \emph{Vulnerable Dependencies} panel discussed CISOs reallocating budget away from traditional tooling toward AI initiatives.
This panel also mentioned new mechanisms for enforcing updates and early use of MCP servers to mediate agentic dependency decisions. 
The \emph{Build Infrastructure} panel showed continued difficulty with reproducible builds and legacy systems.
Participants also mentioned maturing practices such as extending OIDC to reads and treating the container registry as a policy enforcement point.
AI was also discussed in this panel, as participants raised a new unresolved concern over whether AI agents might circumvent build controls the way a resourceful employee always has. 
The \emph{Culture} panel discussed legal departments now driving executive urgency by citing CRA fines directly. 
Participants also described a ``get to data, not debate'' approach, and customer pressure as an underused lever for justifying security investment.

\section{Acknowledgements}
We sincerely thank all Summit participants for their time, openness, and thoughtful contributions. Their shared experiences and suggestions greatly enriched the discussion. The Summit was organized and recorded by Dr. Laurie Williams, Dr. William Enck, and Dr. Ranindya Paramitha.
This material is based upon work supported by the National Science Foundation Grant Nos. 2207008, 2206859, 2206865, and 2206921.
These grants support the Secure Software Supply Chain Summit (S3C2), which comprises researchers from North Carolina State University, Carnegie Mellon University, the University of Maryland, and George Washington University. 
Any opinions expressed in this material are those of the author(s) and do not necessarily reflect the views of the National Science Foundation.

\bibliographystyle{ACM-Reference-Format}
\bibliography{literature}

\appendix

\section{Initial Discussion Questions}
\label{questions}
\begin{enumerate}

\item \textbf{Malicious commits.}  How can malicious commits be detected? What do you think signals a suspicious/malicious commit?  What role does the ecosystem play in detecting malicious commits?

\item \textbf{LLMs and Supply Chain Security.} How are you leveraging the recent advances in ML/AI in securing your software supply chain?  What are the policies around the use of code generation tools in your company?  Do you have a process for choosing safe/secure third-party AI models?

\item \textbf{End-of-life/deprecated/unmaintained/abandoned components.}  Do you proactively monitor for components in products that are end-of-life/deprecated/unmaintained/ abandoned?  If you identify any, what actions do you take?  How big an issue is this for your company? 

\item \textbf{Build Infrastructure.} What is being done (or should be done) to secure the build and deploy process/tooling pipeline (a.k.a SLSA practices)?  Are you working toward reproducible builds?  Do you run your own build server or cloud services?  Do those who use GitHub Actions use self-runners?  Are you seeing increased attention from security researchers and attackers to weaknesses in GitHub Actions?

\item \textbf{Vulnerable dependencies.}  What processes and/or tools do you use to find out that you have a vulnerable dependency? What is your process for evaluating/prioritizing what dependencies to update and actually updating vulnerable dependencies? Do you push a new dependency version with a major or minor release? How do you deal with what happened with NVD last year? Are you using OSV or GitHub Security Advisories more? Do you worry about incorrect and missing information in vulnerability databases?

\item \textbf{Culture.} What changes have you made to support supply chain security/regulatory oscillation?  What do you think is needed to nurture such a security-benefiting culture?

\end{enumerate}

\end{document}